\documentclass[12pt]{article}
\usepackage{hyperref}
\usepackage[utf8]{inputenc}
\usepackage{amsmath}
\usepackage{amsthm}
\usepackage{amsfonts}          
\usepackage{amssymb}           
\usepackage[all]{xy}
\usepackage{biblatex}
\usepackage{booktabs}
\usepackage[a4paper, margin=20mm]{geometry}
\usepackage{tabularx}

\addcontentsline{toc}{section}{Bibliography} 
\bibliography{Bibliography.bib}

\newcommand{\eqdef}{%
  \mathrel{\lower.1mm
    \hbox{$\stackrel{\lower.424ex\hbox{\scriptsize def}}{=}$}}
}

\newcommand{\C}{\ensuremath{\mathbb{C}}}
\newcommand{\Z}{\ensuremath{\mathbb{Z}}}
\newcommand{\N}{\ensuremath{\mathbb{N}}}
\newcommand{\F}{\ensuremath{\mathbb{F}}}
\newcommand{\hv}{\ensuremath{h^\vee}}
\newcommand{\Fun}{\ensuremath{\text{Fun}}}
\newcommand{\reg}{\ensuremath{\text{reg}}}
\newcommand{\Var}{\ensuremath{\text{Var}}}

\newcommand{\sing}{\ensuremath{\text{sing}}}

\newcommand{\rk}{\ensuremath{\text{rk}}}

\newcommand{\tfrak}{\ensuremath{\mathfrak{t}}}
\newcommand{\mfrak}{\ensuremath{\mathfrak{m}}}

\newcommand{\Ann}{\ensuremath{\mathop{\mathrm{{Ann}}}\nolimits}}
\newcommand{\Hom}{\ensuremath{\mathop{\mathrm{{Hom}}}\nolimits}}
\newcommand{\Tor}{\ensuremath{\mathop{\mathrm{{Tor}}}\nolimits}}
\newcommand{\Qlg}{\ensuremath{Q_\mathrm{lg}}}
\newcommand{\Dbar}{\ensuremath{\overline{D}}}

\begin{document}

\begin{titlepage}
  \centering
  \vspace*{30mm}

  {\LARGE\bfseries\boldmath
    Fusion Rings at Prime Height\\[1ex]
    are Complete Intersections
    \par}

  \vspace{15mm}

  {\Large Volker Braun \par}

  \vspace{10mm}

  {\large \today \par}

  \vspace{20mm}

  \begin{abstract}
    \noindent
    This paper investigates the WZW fusion ring when the (shifted)
    height $k+\hv=p$ is a prime number. We define the corresponding
    Landau-Ginzburg model over the finite field mod $p$, and write
    down its fusion potential for all simple, simply connected Lie
    groups regardless of rank. In particular, the mod $p$ fusion ring
    is a complete intersection. Finally, the complete intersection
    property can be lifted up to the fusion ring over the integers,
    albeit non-constructively.
  \end{abstract}

  \vfill
\end{titlepage}

\tableofcontents
\clearpage


\section*{Notation}

\begingroup
\renewcommand{\arraystretch}{1.35}
\begin{tabularx}{\textwidth}{lX}
  $\Z$
  &
    the integers
  \\
  $\F_p$
  &
    finite field with $p$ elements
  \\
  $G$
  &
    a simple simply connected Lie group of rank $n$
  \\
  $R(G)$
  &
    The representation ring, a polynomial ring over $\Z$
  \\
  $J_k\subset R(G)$
  &
    the fusion ideal at level $k$
  \\
  $W$
  &
    the Weyl group of $G$
  \\
  $I_1$, \dots, $I_n$
  &
    the invariants of the Weyl group acting
    linearly on polynomial generators
    $z_1,\dots,z_n\in\F_p[z_1,\dots,z_n]$.
\end{tabularx}
\endgroup

\section{Introduction}

\subsection{Review}

The fusion rings of Wess-Zumino-Witten (WZW) conformal field theories,
or alternatively Grothendieck groups of tilting modules for quantum
groups at roots of unity, can be represented as quotient of the
representation ring of a simple Lie group $G$ by relations, the fusion
ideal~\cite{Gepner}. This is very explicit, the representation ring is
a polynomial ring with $n=\rk(G)$ variables, and for a given level $k$
explicit polynomials generating the fusion ideal $J_k$ can be written
down~\cite{SageFusionRing}. There is more structure, first the Verlinde
formula determines distinct characters, one for each integrable
highest weight at level $k$,
\begin{equation}
  \chi_\mu: R(G)/J_k \to \C
\end{equation}
Hence the variety $V(J_k)$ is just a finite set of points. The fusion
ring also carries a counit and comultiplication, making it a
commutative Frobenius algebra.

For example, the Lie group $G_2$ has the representation ring
$R(G_2)=\Z[x,y]$ generated by two variables: the $7$-dimensional
representation $x$ and the $14$-dimensional adjoint representation $y$.
For any level $k\in \N$ you can then calculate a set of generators
of the fusion ideal $J_k$. Implementations are readily
available~\cite{SageFusionRing}. The relations, for example at level
$k=2$, are
\begin{equation}
  \begin{split}
    J_2
    =&~
       \langle
       x y - x^2 + y + 1,
    \\&\quad
       y^2 - x^3 + 2 x y + 2 x + 2 y,
    \\&\quad
       x y^2 - x^4 + x^2 y + x^3 + y^2 + 2 x^2 - 1
       \rangle
    \\
    =&~
       \langle
       x - y^3 + 2 y,~
       x y - y^3 - y^2 + 2 y + 1
       \rangle
  \end{split}
\end{equation}
In this example, the first set of $3$ generators of the relations come
from Douglas's general formula for all $k$. However, the same
relations can be generated by the $2$ generators on the last line.

On general grounds one needs at least $n=\rk(G)$ generators for the
relations of the fusion ring in $n$ variables, but with a few
exceptions there is no known closed $k$-dependent formula for a
minimal set of generators at arbitrary level. There are however
various closed forms for sets of generators in the literature, just
typically needing more than $n$ generators. For any explicit level one
can then either find another set of $n$ generators that generate the
same ideal, or make the computer run out of memory. So the natural
conjecture is that the fusion ring $R(G)/J_k$ over the integers is a
\textbf{complete intersection}, that is, the fusion ideal $J_k$ is
generated by exactly $n$ generators.

\subsection{Complete intersection}
\label{sec:CI}

The following is known about when the fusion ring is a complete
intersection:
\begin{itemize}
\item The existence of distinct characters for each integrable highest
  weight proves that the complexified fusion ring\footnote{As a matter
    of notation, the tensor product $\otimes$ is always taken over the
    integers in this paper. So for any ring $R$ the tensor product
    $\cdots\otimes R$ is the change of base ring from $\Z$ to the ring
    $R$.}
  \begin{equation}
    R(G)/J_k\otimes \C
  \end{equation}
  is a complete intersection, and one can write down explicit
  generators using the Shape lemma. But generators constructed this
  way are quite far from having integral coefficients, so this does
  not tell us much about the integral case.
\item The rank $1$ case is easy, the $SU(2)$ fusion ring is a complete
  intersection.
\item Gepner's fusion potential~\cite{Gepner} settles all of
  $A_n=SU(n+1)$, and the integral fusion ring $R(SU(n+1))/J_k$ is a
  complete intersection with explicit generators given by the gradient
  of the fusion potential.
\item Gepner and Schwimmer gave a fusion
  potential~\cite{Gepner:1992hz} for $C_n=Sp(2n)$, also settling that
  case.
\item Bouwknegt and Ridout~\cite{BouwknegtRidout2006} proved that
  $G_2$ cannot have an analogous representation-theoretic fusion
  potential constructed from a finite sum over a Weyl-invariant set of
  integral weights. That does not forbid the possible existence as a
  general polynomial, though.
\item Troels Bak Andersen~\cite{Andersen} showed that the rank $2$
  fusion rings are complete intersections for all Lie groups, using
  the Frobenius structure and some diagram chasing to prove that there
  must be $2$ generators without actually constructing them. Hence
  these are also complete intersections over $\Z$, settling
  additionally the case of $G_2$.
\item For small enough level $k$ one can construct the fusion ideal,
  and then try to find $n$ generators. All low-lying cases have been
  worked out, but Gr\"obner basis calculations tend to become very
  slow as the level increases.
\end{itemize}
For other types $B_n=\text{Spin}(2n+1)$, $D_n=\text{Spin}(2n)$, $F_4$,
$E_6$, $E_7$, and $E_8$ the question of whether the fusion ring is a
complete intersection over $\Z$ is open~\cite{Rosenberg2020}.

The whole question about the algebraic structure of the fusion ring is
interesting for the following reason. If it is a complete
intersection, then the author showed in~\cite{Braun2004} that this
implies the equivalence of the twisted equivariant
K-theory~\cite{FHT2008complex, FHT2011loopI, FHT2013loopII,
  FHT2011loopIII} calculation with the RG flow
methods~\cite{AlekseevSchomerus2000, FredenhagenSchomerus2001} to
determine possible decay paths of boundary states in conformal field
theory.

\subsection{Reduction mod \boldmath $p$}

The perhaps natural strategy is to look \textbf{locally} and then try to
piece together global information. Start with the equations over the
complex numbers where they cut out a finite number of points, and
analyze the behavior close to them. This needs to be complemented by
going in the direction of the integer coefficients. Specifically, the
polynomial ring $\C[z_1,~\dots,~z_n]$ has Krull dimension $n$ but
$\Z[z_1,~\dots,~z_n]$ has Krull dimension $n+1$. The extra dimension
comes from the integers, which form a line with points being the prime ideals
generated by the prime numbers. Working locally near that prime $p$
means reduction mod $p$.

Hence, instead of attacking the integral case head-on, we start by
replacing the integers with the finite field $\F_p$ with $p$ a
prime. This field is also known as Galois field $GF(p)$. That is,
consider the fusion ring over this coefficient field
\begin{equation}
  R(G) / J_k \otimes \F_p
  .
\end{equation}
The prime $p$ can of course be any prime, independent of the level
$k$. In the next section, we will analyze an example of fixed level.


\section{Block decomposition}
\label{sec:block}

\subsection{Complexified}

An illustrative example is $G_2$ at level $k=3$, with
$\hv=4$. Douglas'~\cite{Douglas} set of three generators of the fusion
ideal is
\begin{equation}
  \label{eq:IK3Douglas}
  \begin{split}
    J_{k=3}
    ~=~&
       \big\langle
       -x^3 + 2 x y + 2 x + y^2 + y,
    \\ &\quad
       -x^4 + x^3 + x^2 y + x^2 + x y^2 + x y - x + y^2 + y,
    \\ &\quad
       x^4 - 2 x^3 y - x^3 - 2 x^2 y - x^2 + 4 x y^2 + 4 x y
       + y^3 + 3 y^2 + 3 y
         \big\rangle
  \end{split}
\end{equation}
Over the complex numbers two generators suffice, though not simply
the first two of eq.~\eqref{eq:IK3Douglas}; those alone cut out $7$
points. The complexified equations cut out $6$ isolated points
\begin{equation}
  \label{eq:IK3Cx}
  \begin{split}
    J_{k=3} \otimes \C
    ~=~&
       \big\langle
       x((x+2)y-2x^2+x+3),
    \\ &\qquad
         (y-x)(x^3-x^2-2x+1)
         \big\rangle,
    \\
    \Var\big(J_{k=3} \otimes \C\big)
       =~&
          \Big(
          \{x=0\}
          \cup
          \{(x+2)y-2x^2+x+3=0\}
          \Big)
    \\ &\qquad
          \cap
         \Big(
          \{x=y\}
          \cup
          \{x^3-x^2-2x+1=0\}
         \Big).
  \end{split}
\end{equation}
An element of the complexified fusion ring is determined by its
function values at these points. The algebra structure (addition,
multiplication) is just point-wise addition and multiplication of the
function values. That is,
\begin{equation}
  R(G_2) / J_3 \otimes \C = \prod_{i=1}^6 \C 
\end{equation}
The mod-$p$ story is the collision pattern of these six complex points
in the smaller field.

\subsection{\'Etale}

We now consider $p \not= 3, 7$. The same two ideal generators as in
eq.~\eqref{eq:IK3Cx} are still valid generators of
$J_3\otimes\F_p$ (in fact for all $p\not=7$, but at $p=3$ the points
are no longer distinct). They vanish at the point $x=y=0$, but the
coordinates of the other $5$ points are in general not in $\F_p$. In
order to
decompose the fusion ring into blocks we can employ the algebraic
equivalent, which is intersecting with maximal ideals. We obtain three
blocks
\begin{equation}
  R(G_2) / J_3 \otimes \F_p = B_1 \times B_\text{lin} \times B_\text{con}
\end{equation}
The blocks are
\begin{itemize}
\item The origin $m_0 = \langle x,y\rangle$, with block
  \begin{equation}
    B_1 = \F_p[x,y] / \langle x,y \rangle \simeq \F_p
  \end{equation}
\item The line $m_\text{lin} = \langle y-x, x^2 - 3 x - 3 \rangle$,
  with block(s)
  \begin{equation}
    B_\text{lin} =
    \F_p[x] / \langle x^2 - 3 x - 3 \rangle =
    \F_p \times \F_p
    \quad\text{or}\quad
    \F_{p^2}
  \end{equation}
  Which of the two multiplicative structures it is depends on $p$,
  either way this part is a 2-dimensional $\F_p$ algebra.
\item The conic
  $m_\text{con} = \langle y - x^2 + x + 1, x^3-x^2-2x+1 \rangle$ with
  block(s)
  \begin{equation}
    B_\text{con} =
    \F_p[x] / \langle x^3 -x^2 - 2 x +1 \rangle =
    \F_p \times \F_p \times \F_p
    \text{~or~}
    \F_{p^3}
  \end{equation}
  again depending on $p$.
\end{itemize}

\subsection{$\mathbf{G_2}$ lacing}

Next we consider the specific $p=3$, the prime of the long/short
ratio. Now there are genuine nilpotents in the mod-$3$ ring, and we
find
\begin{equation}
  R(G_2) / J_3 \otimes \F_3 =
  \F_3[t] / \langle t^3 \rangle \times \F_{3^3}
\end{equation}
This is an example where clearly something happens at particular
primes, here $p=3$ (and $p=2$ for other groups), independent of the
actual level. These are the prime divisors of $|P/\Qlg|$, for
example for $SU(n+1)=A_n$ they are the divisors of $n+1$ and need not
be small. We will come back to them in
appendix~\ref{sec:otherprimes}, where it turns out that the blocks are
always complete intersections of the simple kind seen above.

\subsection{The interesting case at prime level}
\label{sec:blockG2}

The maximally degenerate case $p=7=k+\hv$ remains, where the shifted
level is a prime number. Here,
\begin{equation}
  (x^3-x^2-2x+1) = (x+2)^3   \mod 7
\end{equation}
and restricting to the two ideal generators of
\eqref{eq:IK3Cx} is not sufficient any more. The ideal still
vanishes at $x=y=0$, so the origin block of the decomposition remains
$B_1 = \F_7$. The only other block is
\begin{equation}
  \begin{split}
    B_z
    =&~
       \F_7[x,y]
       \big/
       \Big\langle
       (x+2)y-2x^2+x+3
       ,~
       y^2+2xy-x^3+y+2x
       \Big\rangle
    \\
    =&~
       \F_7[x,y]
       \big/
       \big\langle
       \tilde{x} \tilde{y}
       ,~
       \tilde{y}^2 - \tilde{x}^3
       \big\rangle
       \qquad
       \text{where}
       \quad
       \tilde{x}=x + 2
       ,~
       \tilde{y}=y - 2x - 2,
  \end{split}
\end{equation}
with the meaning of the subscript $z$ to be explained shortly. To
summarize, the mod-$7$ fusion ring decomposes
\begin{equation}
  \label{eq:G2F7blocks}
  R(G_2) / J_3 \otimes \F_7 =
  B_1 \times B_z
\end{equation}
into a one-dimensional and a $5$-dimensional block. In each case the
$\F_7$ dimension sums up to $6$, the number of Verlinde points. In the
remainder of this paper we will mostly focus on this case where
$k+\hv=p$ is prime.

\subsection{Weight lattice interpretation}
\label{sec:beauville}

The block decomposition eq.~\eqref{eq:G2F7blocks} is actually quite
familiar from Beauville's~\cite{Beauville1996Verlinde} description of
the fusion ring as linear forms, one for each $t \in T^\reg_k /
W$. Let us quickly review his notation. $T\subset G$ is the maximal
torus. In it, there is a finite set of points $T_k\subset T$ defined
by
\begin{equation}
  \label{eq:Tkdef}
  T_k = \big\{
  t \in T
  ~\big|~
  e^\alpha (t) = 1
  \quad \forall \alpha \in
  (k+\hv)Q_\text{lg}
  \big\}
  =
  \Hom\Big(
  P / (k+\hv)Q_\text{lg}
  ,~
  \C^\times
  \Big),
\end{equation}
where $P$ is the weight lattice and $Q_\text{lg}\subset P$ is the
sublattice spanned by the long roots. In the simply laced case, this
is to be understood as all roots. The Weyl group acts on $T_k$ via
reflections, so for a given point it either acts freely or not. The
two cases are customarily labeled as follows:
\begin{itemize}
\item The regular points $T_k^\reg$ are the ones that are not fixed by
  any Weyl group element, that is, where $W$ acts freely.
\item The singular points $T_k^\sing$ are where $W$ has a
  non-trivial stabilizer.
\end{itemize}
Specifically for $G_2$ at level $k=3$, we again recover the $6$
dimensions of the fusion ring as
\begin{equation}
  |T_k| = 147 = 3 \cdot 7^2
  ,\quad
  |T^\reg_k| = 72
  ,\quad
  |T^\reg_k / W| = 6.
\end{equation}
That there are at least $(k+\hv)^{\rk(G)}$ points in $T_k$ is
generically clear from the definition eq.~\eqref{eq:Tkdef}. In other
words, the lattice of points on the torus contains at least that many
in each torus direction
\begin{equation}
  \Big(\Z / (k+\hv) \Big)^{\rk(G)} \subset T_k.
\end{equation}
But the extra factor $3$ is very specific\footnote{Also note that
  there is a typo in Remark 9.9 of~\cite{Beauville1996Verlinde}, the
  factor really is 3 and not 6.} to the group and level. Coming back
to $G_2$ at level $k=3$ it means that, in addition to the expected
$k+\hv=7$-th root of unity $\zeta_7$ we also need a $3$-rd root of unity
$\zeta_3$ to write down the coordinates of points of $T_k$, and,
therefore, of the Verlinde points. Digging deeper, the
Weyl\footnote{We use the convention where the dihedral group $D_\ell$
  is the group with $\ell$ elements.} group $W=D_{12}$ acts in such a
way that the central $\Z_2\subset D_{12}$ maps $\zeta_3$ to
$\zeta_3^{-1}=\zeta_3^2$. The Weyl group orbits of the $72$ points
$T^\reg_k$ decompose into one orbit of points whose torus coordinates
do not involve $\zeta_3$'s, and $5$ orbits that do. Hence the quotient
$T^\reg_k / W$ has the analogous $6 = 1 + 5$ decomposition as
eq.~\eqref{eq:G2F7blocks}.

To handle this case in general, we define the lattice quotient
\begin{equation}
  Z \eqdef P / Q_\text{lg}.
\end{equation}
This is clearly a finite Abelian group, which we list in
table~\ref{table:Z}. Note that $Z$ is not necessarily a factor of
$T_k$. But, under the premise of this paper where $k+\hv=p$ is
prime, $p>\hv$ is automatically not a divisor of $|Z|$ and therefore
\begin{table}[t]
  \centering
  \renewcommand{\arraystretch}{1.25}
  \setlength{\tabcolsep}{6pt}
  \begin{tabular}{@{}l l c l@{}}
    \toprule
    $G$ & $Z=P / Q_\text{lg}$ & $|Z/W|$ & Stabilizers $W_z$ for $z\not=1$\\
    \midrule
    $A_n=SU(n{+}1)$ & $\mathbb Z/(n{+}1)$ & $n{+}1$ & all central \\[2pt]
    $B_n=\mathrm{Spin}(2n{+}1)$
    & $\begin{cases}\mathbb Z/4 & n \text{ odd}\\ (\mathbb Z/2)^2
                                & n \text{ even}\end{cases}$
    & $3$
    & $W(B_n),~W(D_n)$
    \\[2pt]
    $C_n=Sp(2n)$ & $(\mathbb Z/2)^n$ & $n{+}1$
    & $W_{z_j}=W(C_j)\times W(C_{n-j})$
    \\[2pt]
    $D_n=\mathrm{Spin}(2n)$
    & $\begin{cases}\mathbb Z/4 & n \text{ odd}\\ (\mathbb Z/2)^2 & n\text{ even}\end{cases}$
    & $4$ & all central
    \\[2pt]
    $E_6$ & $\mathbb Z/3$ & $3$ & all central \\
    $E_7$ & $\mathbb Z/2$ & $2$ & all central \\
    $E_8$ & $1$ & $1$ & --- \\[2pt]
    $F_4$ & $(\mathbb Z/2)^2$ & $2$ & $W(B_4)$ \\[2pt]
    $G_2$ & $\mathbb Z/3$ & $2$ & $W(A_2)=S_3$ \\
    \bottomrule
  \end{tabular}
  \caption{The group $Z$ with the residual Weyl group
    $W_z=\mathrm{Stab}_W(z)$ of each. All central means that this is
    the full Weyl group.
  }
  \label{table:Z}
\end{table}
\begin{equation}
  T_k \simeq Z \times \big(\Z / p \Z \big)^{\rk(G)}
\end{equation}
By the above lattice argument, the Verlinde points can be collected
into blocks, one for each $W$-orbit
\begin{equation}
  [z]\in Z/W.
\end{equation}
The orbits $Z/W$ are also known as the level-one integrable
weights $P_1^+$. If $z$ is not the class of the identity, then the
residual symmetry is the Weyl group $W$ broken down to its stabilizer,
which we call
\begin{equation}
  W_z \eqdef \text{Stab}_W (z)
  = \big\{
  w \in W
  \big|
  w(z) = z
  \big\}
\end{equation}
and also list in table~\ref{table:Z}. This is the origin of the
subscript-$z$ notation in the previous subsection. In the remainder of
this paper we will always have to consider the different $z$-classes.
While they lead to some technical complications, it turns out that the
main argument works in the same way for each $z$-block. Note that for
simply-laced $G$ every $z\in Z$ is central, that is, fixed by $W$. Only
in the non-simply-laced groups does $W$ sometimes act non-trivially on
$Z$.


\section{Galois-Landau-Ginzburg Models}
\label{seg:LandauGinzburg}

\subsection{A definition}

What the heck is that? Let us attempt a definition. By ``Galois'' we
mean that we are working over the finite field $\F_p$, where $p$ is an
odd prime. A peculiarity of this field is that there are infinitely
many distinct polynomials that all have the same values, for example
\begin{equation}
  z \not= z^p
  ~\in \F_p[z]
  ,\qquad
  \text{yet}
  \qquad
  z = z^p
  ~\forall z\in\F_p
  .
\end{equation}
As a matter of notation, we write $\Fun$ for the functions
distinguished by function value. That is, as function of one variable,
we say that
\begin{equation}
  \label{eq:FunDef}
  z = z^p
  ~ \in \Fun(\F_p).
\end{equation}
The ``Landau-Ginzburg'' part refers to a choice of
superpotential\footnote{Usually denoted $W$, but we reserve that
  letter for the Weyl group} $V$. For example, consider
Gepner's\footnote{Specifically, this is Gepner's $SU(n)$
  superpotential. However, this section does not depend on $SU(n)$.}
\begin{equation}
  \label{eq:LGconf}
  V(z_1, \dots, z_n) =
  \sum_{i = 1}^n z_i^{p+1}
\end{equation}
Unlike the more familiar story over complex numbers, this
superpotential is invariant under any orthogonal $O(n, \F_p)$ transformation
acting on the variables $(z_1, \dots, z_n)$, and not only coordinate
permutations and cyclic rotations. The gradient is
\begin{equation}
  \frac{\partial}{\partial z_i} V(z_1, \dots, z_n) =
  z_i^p
\end{equation}
and the chiral ring (also known as Milnor algebra)
\begin{equation}
  \F_p[z_1, \dots, z_n] \big/ \langle z_1^p, \dots, z_n^p \rangle
\end{equation}
Note that the particular potential eq.~\eqref{eq:LGconf} is at the
\textbf{conformal point} where the only critical point is the origin. The
critical point is degenerate as the Hessian vanishes thanks to
$p\equiv0$:
\begin{equation}
  \frac{\partial^2}{\partial z_i \partial z_j} V(z_1, \dots, z_n) = 0.
\end{equation}

\subsection{General metric}

So far, we used the orthogonal metric. But we are interested in
Weyl-group invariant potentials, and the weight lattice is generally
not orthogonal but has some non-trivial Gram matrix $g=(g_{ij})$. The
analogous conformal $O(g, \F_p)$-invariant potential is
\begin{equation}
  \label{eq:LG}
  V(z_1, \dots, z_n) =
  g(z^p, z)
  =
  \sum_{i,j = 1}^n g_{ij} z_i^p z_j
\end{equation}
with gradient
\begin{equation}
  \frac{\partial}{\partial z_i} V(z_1, \dots, z_n) =
  \sum_{j=1}^n g_{ij} z_j^p
\end{equation}
and Hessian equally vanishing. As the metric is non-degenerate (we assume $p \nmid \det g$), the Gram
matrix can be inverted and the ideal generated by the gradient does
not depend on the metric,
\begin{equation}
  \label{eq:LGgradient}
  \langle \partial_1 V,~ \dots,~ \partial_n V\rangle
  =
  \langle z_1^p,~ \dots,~ z_n^p \rangle
  \quad \in \F_p[z_1, \dots, z_n]
\end{equation}
In other words, the chiral ring is identical to the orthonormal
Landau-Ginzburg model eq.~\eqref{eq:LGconf}, and equals the polynomial
quotient ring
\begin{equation}
  \label{eq:chiralFun}
  \F_p[z] /
  \langle \partial_1 V,~ \dots,~ \partial_n V\rangle
  =
  \F_p[z] /
  \langle z_1^p,~ \dots,~ z_n^p \rangle.
\end{equation}

\subsection{Quotient by the Weyl group}
\label{sec:orbifoldWeyl}

We are specifically interested in working on the weight lattice of a
Lie group. The Weyl group $W(G)$ acts linearly on points of the Lie
algebra of the mod-$p$ maximal torus
\begin{equation}
  (z_1, \dots, z_n) \in
  \mathfrak{t}(\F_p)
\end{equation}
leaving the conformal Landau-Ginzburg potential $V$
invariant. That is,
\begin{equation}
  V
  \in \F_p[z_1,~ \dots,~ z_n]^W = \F_p[I_1,~ \dots,~ I_n]
\end{equation}
where we define the polynomials $I_k$ to be a chosen basis of the
invariants\footnote{Just to clarify, in this paper $J_k$ stands for
  the fusion ideal and the $I_k$ are invariant polynomials.}
polynomials under the action of the Weyl group. For example consider
the $SU(n+1)$ case where the Weyl group is symmetric permutations,
there the invariants are the $n$ elementary symmetric polynomials. The
general case needs some justification, as usually the ring of
invariant polynomials is generated by more than $n$ invariant
polynomials subject to relations between them. However, if the base
ring is a field and the group action is generated by reflections then
Chevalley–Shephard–Todd theorem states that the ring of invariants is
again a polynomial ring. The proof only needs to divide by $|W|$ for
averaging, so also holds over $\F_p$ if $p$ does not divide $|W|$. For
\hbox{(Krull-)}dimensional reasons the number of invariants then also
has to equal the number of variables $n$. In particular, this is a
smooth quotient without orbifold twisted sector states.

The chiral ring on the quotient is, therefore,
\begin{equation}
  \F_p[I_1, \dots, I_n] \big/
  \big\langle
  \tfrac{\partial V}{\partial I_1},~
  \dots,~
  \tfrac{\partial V}{\partial I_n}
  \big\rangle
\end{equation}
at the conformal point. This Jacobian ideal will reappear in the
fusion ring in the next section. In the remainder of this section we
consider the massive case, where the chiral ring can be identified
with a ring of functions.

\subsection{Side quest: Massive deformation}

Although not at all used in the following, this is too neat to not
mention. Over $\F_p$ there is no absolute value, so there are no real
masses, no mass gap, and no soliton spectrum computed from
$|V(z) - V(w)|$. However, it still makes sense to talk about it in the
algebraic sense, that is, a deformation that makes all critical points
non-degenerate. There is a long history of deformations over complex
numbers~\cite{Gepner,Intriligator,Vafa}, and specifically for $SU(n)$
giving rise to the quantum cohomology ring of a
Grassmannian~\cite{Witten}. The natural choice in the finite field
case is to subtract\footnote{The sign matters here. You either get
  critical points in $\F_p$, or in $\F_{p^2} \setminus \F_p$.} a
quadratic term from~\eqref{eq:LG}, that is,
\begin{equation}
  \label{eq:LGmass}
  \begin{split}
  V_\text{mass}(z_1, \dots, z_n) =&~
  \frac{1}{p + 1}
  g(z^p, z)
  -
  \frac{1}{2} g(z, z)
  \\
  =&~
  \frac{1}{p + 1}\sum_{i,j = 1}^n g_{ij} z_i^p z_j
  -
  \frac{1}{2}
  \sum_{i,j = 1}^n g_{ij} z_i z_j
  \end{split}
\end{equation}
Note that while the overall normalization is immaterial, the relative
numerical coefficient between the two terms is not. Both $p+1$ and $2$
are invertible in $\F_p$ for odd prime $p$. Now the gradient is
\begin{equation}
  \frac{\partial}{\partial z_i} V_\text{mass}(z_1, \dots, z_n) =
  \sum_{j=1}^n g_{ij} \big( z_j^p - z_j \big)
\end{equation}
and the Hessian
\begin{equation}
  \label{eq:Hessian}
  \frac{\partial^2}{\partial z_i \partial z_j}
  V_\text{mass}(z_1, \dots, z_n) =
  -g_{ij}.
\end{equation}
We observe that now every point $(z_1, \dots, z_n) \in \F_p^n$ is an
isolated critical point. This is also analogous to the Tate–Oort
deformation~\cite{TateOort} from the infinitesimal group scheme to the
étale one. From a physics perspective, this is an example of an
integrable deformation~\cite{DiFrancescoLesageZuber1993} but extended
to the mod-$p$ setting. In other words, the chiral ring equals the
polynomial quotient ring
\begin{equation}
  \label{eq:chiralFunMass}
  \F_p[z] /
  \langle \partial_1 V_\text{mass}, \dots, \partial_n V_\text{mass}\rangle
  =
  \F_p[z] /
  \langle z_1^p-z_1, \dots, z_n^p-z_n \rangle
  =
  \Fun\big( \F_p^n,~ \F_p \big)
\end{equation}
and can be identified with the functions~\eqref{eq:FunDef} in $n$ variables.

Now orbifold the massive theory by the Weyl group $W(G)$. The massive
deformation Landau-Ginzburg potential is equally invariant,
\begin{equation}
  V_\text{mass}
  \in \F_p[z_1,~ \dots,~ z_n]^W = \F_p[I_1,~ \dots,~ I_n]
\end{equation}
By construction, each element of $\F_p[I_1, \dots, I_n]$ defines a
$W$-invariant function on the Lie algebra $\mathfrak{t}(\F_p)$ of the maximal
torus. But
the elements of the chiral ring can only be evaluated at critical
points where $\tfrac{\partial V_\text{mass}}{\partial I_j}$
vanishes. Therefore, to generalize eq.~\eqref{eq:chiralFunMass} we
need another ingredient.

The Weyl group acts via reflections, so for a given point it either
acts freely or not. First consider the \emph{regular} case, where the
action is free. The chain rule gives
\begin{equation}
  \label{eq:chainMass}
  \frac{\partial V_\text{mass}}{\partial z_i} =
  \sum_{j=1}^n \frac{\partial I_j}{\partial z_i}
  \frac{\partial V_\text{mass}}{\partial I_j}.
\end{equation}
In particular, any critical point with respect to the invariants is
also a critical point with respect to the $z_i$, and hence the image
of a point in $\F_p^n$.
As we will review later in subsection~\ref{sec:alternator}, the
determinant of the Jacobian $\tfrac{\partial I_j}{\partial z_i}$ is
the product of the positive roots
\begin{equation}
  \det\big(\tfrac{\partial I_j}{\partial z_i}\big)
  = c \prod_{\alpha > 0} \alpha
  ,\quad
  c \in \F_p^\times, 
\end{equation}
the proof again extending to the finite field $\F_p$ if the prime $p$
does not divide $|W|$. At a regular point the Jacobian is therefore
invertible, and since the left hand side of eq.~\eqref{eq:chainMass}
vanishes at every point of $\F_p^n$ so does
$\tfrac{\partial V_\text{mass}}{\partial I_j}$. Hence the regular
points are again isolated non-degenerate critical points. It remains
to consider the \emph{singular} case where
$z^{(0)}=(z_1,~\dots,~z_n)$ is fixed by a reflection in the Weyl
group. There, the determinant of the Jacobian is odd and forced to
vanish. Suppose its image were a critical point of $V_\text{mass}$
as a function of the invariants. Then differentiating
eq.~\eqref{eq:chainMass} once more yields the Hessian at $z^{(0)}$ as
\begin{equation}
  \frac{\partial^2 V_\text{mass}}{\partial z_i \partial z_j}
  =
  \sum_{k,\ell=1}^n
  \frac{\partial I_k}{\partial z_i}
  \frac{\partial^2 V_\text{mass}}{\partial I_k \partial I_\ell}
  \frac{\partial I_\ell}{\partial z_j},
\end{equation}
whose rank is at most the rank of the Jacobian and hence less than
$n$. This contradicts that the Hessian eq.~\eqref{eq:Hessian} is the
non-degenerate constant matrix $-g$. Hence the singular points are not
critical points. To summarize, the untwisted sector of the orbifold
chiral ring over the finite field $\F_p$
\begin{equation}
  \label{eq:LGFun}
  \F_p[I_1, \dots, I_n] \big/
  \big\langle
  \tfrac{\partial V_\text{mass}}{\partial I_1},~
  \dots,~
  \tfrac{\partial V_\text{mass}}{\partial I_n}
  \big\rangle
  =
  \Fun\big(
  \mathfrak{t}^\text{reg}(\F_p),~ \F_p
  \big)^W
\end{equation}
is the ring of Weyl-invariant $\F_p$-valued functions on the regular
points of the Lie algebra of the maximal torus.


\section{Cartan Linearization}

\subsection{Identity block as a kernel}

The torus lattice points $T_k^\reg$ define characters of $R(G)/J_k$,
invariant under the Weyl group~\cite{Beauville1996Verlinde}. So only
the orbits $T_k^\reg/W$ matter, and we can generally identify the part
of the fusion ring coming from $[1] \in Z/W$ as the points in the
kernel of the power-$p=k + \hv$ map\footnote{Note that the image $t^p$
  is in general no longer a regular point, while the points in the
  kernel are by definition regular.}
\begin{equation}
  \label{eq:psi_pT}
  \psi^p_T: T_k^\reg/W \longrightarrow T_k/W
  ,\quad
  t \mapsto t^p,
\end{equation}
that is, where $t^p = 1$. On the level of the fusion ring, we write
elements as polynomials in $R(G)=\Z[x_1, \dots, x_n]$ with the
generator $x_i$ corresponding to a representation of dimension
$\dim x_i$. There, the power-$p$ map corresponds to the Adams
operation. On a representation with weights $\mu$ and coefficients
$a_\mu\in\Z$, this is defined to be the map
\begin{equation}
  \psi^p_\chi: R(G) \longrightarrow R(G)
  ,\quad
  \sum a_\mu e^\mu \mapsto \sum a_\mu e^{p\mu}
\end{equation}
Reducing modulo $p$, that is, taking coefficients $a_\mu\in\F_p$, Adams
simplifies to the Frobenius operation
\begin{multline}
  \psi^p_{\chi\otimes \F_p}: R(G)\otimes \F_p \longrightarrow
  R(G)\otimes \F_p
  ,\quad
  \sum a_\mu e^\mu \mapsto \sum a_\mu e^{p\mu} =
  \\[1ex]
  =
  \sum \big(
  a_\mu e^\mu
  \big)^p =
  \sum_{\ell_1 + \cdots + \ell_r = p}
  \underbrace{
    \frac{
      p!
    }{
      \ell_1! \cdots \ell_r!
    }
  }_{
    0
    \text{ unless }
    \ell_i=p
  }
  \big(
  a_{\mu_1} e^{\mu_1}
  \big)^{\ell_1}
  \cdots
  \big(
  a_{\mu_r} e^{\mu_r}
  \big)^{\ell_r}
  =
  \left(\sum a_\mu e^\mu\right)^p
\end{multline}
The fusion ideal $J_k$ is characterized by the character vanishing at
the points $T_k^\reg$, so we can think of the fusion ring embedded
into the ring of functions on $T_k^\reg$. When we restrict evaluation
of the weights to the kernel of $\psi^p_T$ then the Adams operation
of any representation $x\in R(G)$ evaluates to its dimension,
\begin{equation}
  t \in \ker(\psi^p_T) = \{t ~|~ t^p = 1\} \subset T_k^\reg/W
  \quad \Leftrightarrow \quad
  \psi^p_\chi(x)(t) = x(t^p) = \dim x
  \quad \forall x \in R(G)
\end{equation}
To summarize, we linked the power-$p$ map on $T_k^\reg$ with the
Frobenius operation
\begin{equation}
  \psi^p_{J\otimes \F_p}: R(G)/J_k\otimes \F_p
  \longrightarrow
  R(G)/J_k\otimes \F_p,
\end{equation}
and the kernel of $\psi^p_T$ corresponds, on the level of rings, to
the fiber of the Frobenius operation over the identity. That is, the
identity block of the mod-$p$ fusion ring is the quotient by the ideal
generated by all $\psi^p_\chi(x) - \dim x$,
\begin{equation}
  \label{eq:B1psi}
  \begin{split}
  B_1
    =&~ \big(R(G)/J_k \otimes \F_p\big)
       \big/
       \big\langle
       \psi^p_\chi (x) - \dim x
       ~\big|~
       x \in R(G)
       \big\rangle
    \\
    =&~ \big(R(G) \otimes \F_p\big)
       \big/
       \big\langle
       J_k,~
       \psi^p_\chi (x_1) - \dim (x_1),~
       \dots,~
       \psi^p_\chi (x_n) - \dim (x_n)
       \big\rangle
    \\
    =&~ \big(R(G) \otimes \F_p\big)
       \big/
       \big\langle
       J_k,~
       (x_1 - \dim x_1)^p,~
       \dots,~
       (x_n - \dim x_n)^p
       \big\rangle
    \\
    =&~ \F_p[u]
       \big/
       \big\langle
       J_k,~ u_1^p,~ \dots, u_n^p
       \big\rangle
    \\
    =&~ \F_p[P/pP]^W
       \big/
       J_k
  \end{split}
\end{equation}
where, in the next-to-last line, we switch to new coordinates
$u_i = x_i - \dim x_i$ where the relations simplify to
$u_i^p=0$. The coordinate change between $x$ and $u$ is just a
shift by constants, so clearly invertible. We think of the fusion
ideal as an ideal in the $u$-coordinates in the following.

In the last line we used that $R(G)\otimes\F_p = \F_p[P]^W$ surjects
onto the invariants $\F_p[P/pP]^W$ of the group ring, as averaging
over $W$ commutes with the quotient for $p \nmid |W|$. The relations
$u_i^p = \psi^p_\chi(x_i) - \dim x_i$ lie in the kernel of this
surjection, since $e^{p\mu}=1$ in $\F_p[P/pP]$. Note, however, that
the kernel is in general strictly larger than
$\langle u_1^p,\dots,u_n^p\rangle$. For example, for $SU(2)$ we
have $\F_p[P/pP]^W = \F_p[u]/\langle u^{(p+1)/2}\rangle$ of
dimension $\tfrac{p+1}{2}$, not $\F_p[u]/\langle u^p\rangle$. The
additional relations annihilate the Weyl denominator and hence are
already contained in the fusion ideal on the identity block, see
section~\ref{sec:weyl}.

\subsection{To the Lie algebra}

So far we are still on the maximal torus, but the Landau-Ginzburg
model lives on the Lie algebra. More specifically, the identity block
is the Frobenius kernel in the above sense, and to relate it to the
Landau-Ginzburg side we should apply the same recipe. We immediately
recognize the Frobenius kernel of the Lie algebra as the chiral ring
\begin{equation}
  S \eqdef \F_p[z_1, \dots, z_n] / \langle z_1^p, \dots, z_n^p \rangle,
\end{equation}
of the Landau-Ginzburg model at the conformal point, denoted $S$ in
the following. It carries the usual action of the Weyl group, linear
on the coordinates $z_1$, $\dots$, $z_n$.

Now, to relate maximal torus and Lie algebra we morally would like to
pick a section $s: T\to \tfrak$ of the short exact sequence
\begin{equation}
  0
  \longrightarrow
  \Z^n
  \longrightarrow
  \tfrak
  \stackrel{\text{exp}}{\longrightarrow}
  T
  \longrightarrow
  1
\end{equation}
but that does not work naively as the $p$-torsion points of $T$, where
$t^p=1$, only contain the identity as $\F_p$-point. What we can write
down, however, is a point of $T$ with coordinates being functions of
$z\in S$. Pick a basis of weights $\omega_1,~\dots,~\omega_n \in
P$. Then a section is a map
\begin{equation}
  s:  \F_p[P/pP] \to S
\end{equation}
satisfying
\begin{itemize}
\item Ring homomorphism
  \begin{equation}
    s(\omega_i + \omega_j) =
    s(\omega_i) s(\omega_j)
  \end{equation}
\item Tangency
  \begin{equation}
    s(\omega_j) = 1 + z_j + O(z^2)
  \end{equation}
\item Equivariance
  \begin{equation}
    s(w \cdot \omega_j) = w \cdot s(\omega_j)
  \end{equation}
\end{itemize}
There is no unique choice of section, but by Maschke's theorem it is
clear that at least one must exist. A canonical choice is the product
over the positive roots
\begin{equation}
  s(\omega_j) =
  \prod_{\alpha \in \Phi^+}
  E( (\alpha,\alpha)/2 \cdot [\alpha^\vee : \alpha_j^\vee] / \hv \cdot \alpha )
\end{equation}
where $E$ is the truncated exponential.

\subsection{The map}

With this notation, we define
the map
\begin{equation}
  \theta:
  \F_p[u_1,~ \dots,~ u_n] \longrightarrow S^W
  ,\quad
  u_i \mapsto \chi_{\omega_i}(s) - \dim \chi_{\omega_i}
\end{equation}
In words, for the representation $V_{\omega_i}$ with highest weight
$\omega_i$, we have the character decomposition
\begin{equation}
  \chi_{\omega_i} = \sum_\mu m_\mu e^\mu  \in \Z[P]^W,
\end{equation}
summing over all weights $\mu\in P$ with integral coefficients
$m_\mu$. Evaluating at the point $s$ of the section amounts to
replacing $e^\mu \to s(\mu)$. Written out in coordinates, the map
$\theta$ is therefore
\begin{equation}
  \theta(u_i) =
  \chi_{\omega_i}(s) - \dim \chi_{\omega_i} =
  \sum_\mu m_\mu s(\mu) - \sum_\mu m_\mu =
  \sum_\mu m_\mu \big(s(\mu) - 1 \big)
\end{equation}
By construction, it is a ring homomorphism
\begin{equation}
  \theta(u_i + u_j) = \theta(u_i) + \theta(u_j)
  ,\quad
  \theta(u_i u_j) = \theta(u_i) \theta(u_j)
\end{equation}
and satisfies $\theta(u_i)^p =0$. More precisely, $\theta$ is
the restriction of the section $s$ to the $W$-invariants, that is, it
factors through
\begin{equation}
  \label{eq:theta}
  \theta:
  \F_p[u_1,~ \dots,~ u_n]
  \twoheadrightarrow
  \F_p[P/pP]^W
  \stackrel{s}{\longrightarrow}
  S^W.
\end{equation}
The section $s: \F_p[P/pP] \to S$ is a $W$-equivariant ring
isomorphism: by tangency the images $s(\omega_j) - 1 = z_j + O(z^2)$
generate the maximal ideal of $S$ modulo its square, so by Nakayama's
lemma it is surjective, and both sides have dimension $p^n$. For
$p\nmid|W|$ it therefore restricts to an isomorphism
$\F_p[P/pP]^W \simeq S^W$ of the invariant subrings.

\subsection{Example}

The purpose of this section is of course not to show that
$\F_p[u]/u^p \simeq \F_p[z]/z^p$, this much is obvious. For example,
consider the $G_2$ example at $p=7$ from section~\ref{sec:block} and
use Bourbaki labelling: $\alpha_1$ short, $\alpha_2$ long, with
$\langle\alpha_1,\alpha_2^\vee\rangle = -1$ and
$\langle\alpha_2,\alpha_1^\vee\rangle = -3$. The fundamental
weights, which coincide with the highest short root and the highest
root, are
\begin{equation}
  \omega_1 = 2\alpha_1+\alpha_2
  ,\qquad
  \omega_2 = 3\alpha_1+2\alpha_2
  .
\end{equation}
The simple reflections $w_1, w_2 \in W$ act by
\begin{equation}
  w_i(\omega_j) = \omega_j -
  \delta_{ij}\alpha_i.
\end{equation}
Each $w_i$ squares to the identity, $w_1w_2$ has order 6, and together
they generate the dihedral group of order 12. On the multiplicative
torus coordinates $v_1 = e^{\omega_1}$, $v_2 = e^{\omega_2}$, the
action is
\begin{equation}
  w_1:
  \begin{pmatrix}
    v_1 \\ v_2
  \end{pmatrix}
  \mapsto
  \begin{pmatrix}
    v_1^{-1}v_2 \\
    v_2
  \end{pmatrix}
  ,\qquad
  w_2:
  \begin{pmatrix}
    v_1 \\ v_2
  \end{pmatrix}
  \mapsto
  \begin{pmatrix}
    v_1 \\
    v_1^{3}v_2^{-1}
  \end{pmatrix}
\end{equation}
On the linear coordinates $z_1, z_2\in P\otimes\mathbb F_7$ the Weyl
group action is linear:
\begin{equation}
  w_1:
  \begin{pmatrix}
    z_1 \\ z_2
  \end{pmatrix}
  \mapsto
  \begin{pmatrix}
    -z_1+z_2 \\
    z_2
  \end{pmatrix}
  ,\qquad
  w_2:
  \begin{pmatrix}
    z_1 \\ z_2
  \end{pmatrix}
  \mapsto
  \begin{pmatrix}
    z_1 \\
    3z_1 - z_2
  \end{pmatrix}
  .
\end{equation}
Note that for low-lying degrees the map can be taken to be a single
component-wise truncated exponential, but for higher levels this is
not true in general.


\section{Weyl Denominator}
\label{sec:weyl}

\subsection{Fusion ideal as Annihilator}

So far, we have introduced the torus lattice $T^\reg_k$ but not used
its relation to the fusion ideal. According
to~\cite{Beauville1996Verlinde} the fusion ideal has a simple
description in terms of the torus lattice points $T_k$, it is the
functions vanishing at the regular points $T^\reg_k$. This is usually
complemented by the Weyl denominator
\begin{equation}
  D \eqdef
  e^\rho \prod_{\alpha\in\Phi^+}
  (1-e^{-\alpha})
  \quad\in
  \Z[P]
\end{equation}
where $\rho$ is the Weyl vector, that is, the half-sum of the
positive roots $\Phi^+$. As we are only considering simply-connected
$G$, it is nevertheless integral. The significance of the Weyl
denominator is that it vanishes precisely at the \emph{singular}
points $T^\sing_k$. So a function $f$ vanishes on the regular points
if and only if the product $f\cdot D$ vanishes on all points of $T_k$,
\begin{equation}
  \label{eq:vanishingJk}
  J_k
  = \big\{ f(t) = 0 \quad\forall t \in T^\reg_k \big\}
  = \big\{ D(t) \cdot f(t) = 0 \quad \forall t \in T_k \big\}
  \subset \Z[P]^W = R(G)
\end{equation}
There is a subtlety here, in that we have to evaluate polynomials with
integral coefficients at points that are decidedly not integral, but
rather only defined over complex numbers or some cyclotomic
field. Naively changing the polynomial base ring to the finite field
$\F_p$ and then evaluating at the regular points produces oddities
with zero divisors like $\F_p[\sqrt{p}]$ that make it hard to
calculate if something vanishes.

Instead, let us first rephrase the vanishing as a ring-theoretic
condition. By Fourier transformation, the complex-valued functions on
$T_k$ contain the integral group ring
\begin{equation}
  \Z\big[P/(k+\hv)Q_\text{lg}\big] =
  \Z[P] \big/ \big<
  e^{(k+\hv)\mu} - 1
  ~\big|~
  \mu\in Q_\text{lg}
  \big>
  \subset
  \Fun\big(T_k, \C\big)
\end{equation}
see eq.~\eqref{eq:Tkdef}. The Weyl denominator $D$ descends to
\begin{equation}
  \Dbar \in \Z\big[P/(k+\hv)Q_\text{lg}\big]
\end{equation}
on the quotient. The image of multiplication by $\Dbar$ can still be
thought of as a $R(G)$-module, where the action of the representation
ring is induced from
\begin{equation}
  R(G) = \Z[P]^W
  \subset \Z[P]
  \twoheadrightarrow  \Z\big[P/(k+\hv)Q_\text{lg}\big].
\end{equation}
As $R(G)$-module, this is of course again the fusion ring
\begin{equation}
  R(G) / J_k =
  R(G) \cdot \Dbar =
  R(G) / \Ann_{R(G)}(\Dbar)
\end{equation}
where we identified the fusion ideal $J_k$ with the \emph{Annihilator}
ideal defined as
\begin{equation}
  \Ann_{R(G)}(\Dbar) \eqdef
  \big\{
  \chi \in R(G)
  ~\big|~
  \chi \Dbar = 0 \in
  \Z\big[P/(k+\hv)Q_\text{lg}\big]
  \big\}.
\end{equation}
We stress again that this is just a ring-theoretic rewriting of
\emph{vanishing at the regular points} and equivalent to
eq.~\eqref{eq:vanishingJk}. The quotient by the relations
$e^{(k+\hv)\mu} = 1$, $\mu\in Q_\text{lg}$ simply implements
translations by $(k+\hv)Q_\text{lg}$ back into the alcove via the
Kac-Walton reduction rule.

\subsection{The Alternator}
\label{sec:alternator}

We aim to use the section map $\theta$ from eq.~\eqref{eq:theta} to
map the fusion ideal, generated by the annihilator of the Weyl
denominator, to the Landau-Ginzburg side. Even without knowing
$\theta$, there is a symmetry consideration that makes this easy. The
Weyl group is generated by reflections in the weight lattice, so any
group element either reverses or preserves the orientation. Let
$\epsilon$ be the sign map
\begin{equation}
  W \stackrel{\epsilon}{\longrightarrow} \big\{ +1,~ -1 \big\}
\end{equation}
The Weyl denominator is the (up to a numerical coefficient) unique
generator of the anti-invariants
\begin{equation}
  D \cdot \Z[P]^W
  =
  \Z[P]^\epsilon 
  \eqdef
  \left\{
    f(w(x)) = \epsilon(w) f(x)
    ~\big|~
    w \in W
  \right\}.
\end{equation}
The overall numerical constant is $\pm 1$ if the base ring is $\Z$, or
$\F_p^\times = \F_p\setminus \{0\}$ in the finite-field case. On the
Landau-Ginzburg side the alternator is easily identified. For a
reflection $w\in W$, an anti-invariant function has to vanish at the
fixed hyperplane. The (up to a numerical coefficient) unique
generating function vanishing on each reflection hyperplane of the
root system is the product
\begin{equation}
  \delta = \prod_{\alpha\in \Phi^+} \alpha
  \quad \in \Z[z_1,~\dots,~z_n]
\end{equation}
of linear functions vanishing at the reflection hyperplanes of the
positive roots. Its reduction mod $p$ is the unique generator of the
anti-invariants on the Landau-Ginzburg side, that is,
\begin{equation}
  \label{eq:epsilonDelta}
  \F_p[z_1,~\dots,~z_n]^\epsilon
  = \delta \cdot \F_p[z_1,~\dots,~z_n]^W
  = \delta \cdot \F_p[I_1,~\dots,~I_n]
\end{equation}
where the last step again used Chevalley from
subsection~\ref{sec:orbifoldWeyl} and requires $p\nmid
|W|$. What other anti-invariant quantity is there? Of course the
Jacobian of the invariants. By~\cite{BourbakiLie456}, this also equals
the alternator up to a numerical constant $c$,
\begin{equation}
  \delta
  =
  c \cdot
  \det\big(\tfrac{\partial I_j}{\partial z_i}\big)
  .
\end{equation}

\subsection{Reduction mod $\mathbf{p}$}

Apart from the Landau-Ginzburg alternator, nothing in
section~\ref{sec:weyl} so far referenced finite fields or any
particular level, but we now return to $k+\hv=p$ prime and the
reduction of the base ring. Since the right hand side in the short
exact sequence
\begin{equation}
  0 \longrightarrow
  J_k \longrightarrow
  R(G)
  \stackrel{
    \cdot \Dbar
  }{
    \longrightarrow
  }
  R(G) \cdot \Dbar
  \longrightarrow
  0
\end{equation}
is a subgroup of the free Abelian group $\Z[P/p\Qlg]$, hence itself
free, we have $\Tor_1\big(R(G) \cdot \Dbar,~ \F_p\big)=0$ and the
short sequence stays exact mod $p$,
\begin{equation}
  \label{eq:SESmodp}
  0 \longrightarrow
  J_k \otimes \F_p \longrightarrow
  R(G) \otimes \F_p
  \longrightarrow
  \big(R(G) \cdot \Dbar\big) \otimes \F_p
  \longrightarrow
  0.
\end{equation}
Here, we denote by
\begin{equation}
  \Dbar_p \in
  \F_p\big[P/p \Qlg\big]
\end{equation}
the reduction of the Weyl denominator mod $p$. To identify the kernel
in eq.~\eqref{eq:SESmodp} with the annihilator of $\Dbar_p$ we still
need that the natural map
\begin{equation}
  \label{eq:noPtorsion}
  \big(R(G) \cdot \Dbar\big) \otimes \F_p
  \longrightarrow
  \F_p\big[P/p\Qlg\big]
\end{equation}
is injective, or, equivalently, that the quotient
$\Z[P/p\Qlg] / \big(R(G)\cdot\Dbar\big)$ has no $p$-torsion. This
again follows from identifying
\begin{equation}
  R(G)\cdot\Dbar = \Z[P/p\Qlg]^\epsilon  
\end{equation}
with the anti-invariants. The anti-invariants are saturated in
$\Z[P/p\Qlg]$, hence the map eq.~\eqref{eq:noPtorsion} is injective
with image $\big(R(G)\otimes\F_p\big)\cdot\Dbar_p$. In other words,
the fusion ideal over the finite field is simply the annihilator
\begin{equation}
  J_k \otimes \F_p = \Ann_{R(G)\otimes \F_p}( \Dbar_p )
\end{equation}

\subsection{The identity block}

In general, the lattice $P\supset Q_\text{lg}$. Comparing the previous
subsection with eq.~\eqref{eq:B1psi}, the projection onto the identity
block is the image under the natural quotient map
\begin{equation}
  \F_p[P/p \Qlg]
  \twoheadrightarrow
  \F_p[P/p P].
\end{equation}
The identity block of the fusion ideal is, therefore, the annihilator
of the Weyl denominator in the invariants of this smaller ring, and
\begin{equation}
  B_1 = \F_p[P/p P]^W \big/ \Ann_{\F_p[P/p P]^W}( \Dbar_p ).
\end{equation}

\subsection{Landau-Ginzburg Annihilator}

The section map $\theta$ from eq.~\eqref{eq:theta} defines an
isomorphism
\begin{equation}
  \theta = s\big|_{\F_p[P/pP]^W}:
  \F_p[P/pP]^W
  \stackrel{\sim}{\longrightarrow}
  S^W
\end{equation}
and further quotienting by the identity block of the fusion ideal
identifies
\begin{equation}
  B_1 =
  \F_p[P/pP]^W
  \big/
  \Ann_{\F_p[P/p P]^W}( \Dbar_p )
  \stackrel{\sim}{\longrightarrow}
  S^W / \Ann_{S^W}\big(\theta(\Dbar_p)\big)
\end{equation}
Here the Weyl denominator is anti-invariant rather than invariant, and
we write $\theta(\Dbar_p) \eqdef s(\Dbar_p) \in S$ for its image
under the full equivariant isomorphism $s$.
It is anti-invariant in $S$. As $p\nmid |W|$, taking anti-invariants
commutes with the quotient by
$\langle z_1^p,~\dots,~z_n^p\rangle$, so according to
section~\ref{sec:alternator} the image of the Weyl denominator must
be of the form
\begin{equation}
  \theta(\Dbar_p) =
  h \cdot
  \det\big(\tfrac{\partial I_j}{\partial z_i}\big)
  ,\qquad
  h \in S^W.
\end{equation}
Symmetry alone does not determine $h$, but the tangency condition
does to lowest order: Since $s(\mu) = 1 + \mu + O(z^2)$, we have
\begin{equation}
  s(\Dbar_p) =
  s(\rho) \prod_{\alpha\in\Phi^+} \big(1 - s(-\alpha)\big)
  =
  \prod_{\alpha\in\Phi^+} \alpha + \text{higher order}
  =
  \delta + \text{higher order}.
\end{equation}
Comparing the terms of lowest degree, $h$ has a non-zero\footnote{
  This assumes that $\delta$ does not vanish. If $\delta$ does vanish
  in $S$, which happens precisely when the identity block is empty,
  then so does $\theta(\Dbar_p)$ and both annihilators are all of
  $S^W$.}  constant term and is, therefore, a unit in the local ring
$S^W$. Multiplication by a unit does not change the annihilator, so
\begin{equation}
  \Ann_{S^W}\big(\theta(\Dbar_p)\big)
  =
  \Ann_{S^W}\Big(
  \det\big(\tfrac{\partial I_j}{\partial z_i}\big)
  \Big).
\end{equation}
All that remains is to make this annihilator ideal explicit. That
is, for $f\in S^W$, we need to decide when
\begin{equation}
  f \cdot \det\big(\tfrac{\partial I_j}{\partial z_i}\big)
  \in
  \big\langle z_1^p, \dots, z_n^p \big\rangle
  =
  \left\langle
    \tfrac{\partial V}{\partial z_1}
    ,~\dots,~
    \tfrac{\partial V}{\partial z_n}
  \right\rangle
  \subset
  \F_p[z_1,\dots,z_n]
\end{equation}
where we have used eq.~\eqref{eq:LGgradient} to bring in the conformal
Landau-Ginzburg potential $V$. Note that the left side is
anti-invariant by construction, so we only need to consider the
anti-invariant part of the ideal on the right.

The chain rule applied to the Landau-Ginzburg potential
eq.~\eqref{eq:LG} gives
\begin{equation}
  \frac{\partial V}{\partial z_i} =
  \sum_{j=1}^n
  \frac{\partial I_j}{\partial z_i}
  \frac{\partial V}{\partial I_j}
\end{equation}
While the matrix $\nabla_{ij} = \tfrac{\partial I_j}{\partial z_i}$
clearly cannot be inverted, it has an adjugate (the transpose of the
cofactor matrix) satisfying
\begin{equation}
  \mathrm{adj}(\nabla) \nabla = \det(\nabla) \mathbf{1}_{n\times n}
\end{equation}
In terms of ideals generated by gradients, these two facts define the
chain of inclusions
\begin{equation}
  \det\big(\tfrac{\partial I_j}{\partial z_i}\big)
  \left\langle
    \frac{\partial V}{\partial I_1}
    ,~\dots,~
    \frac{\partial V}{\partial I_n}
  \right\rangle
  \subseteq
  \left\langle
    \frac{\partial V}{\partial z_1}
    ,~\dots,~
    \frac{\partial V}{\partial z_n}
  \right\rangle
  \subseteq
  \left\langle
    \frac{\partial V}{\partial I_1}
    ,~\dots,~
    \frac{\partial V}{\partial I_n}
  \right\rangle
\end{equation}
Now take the anti-invariant parts, that is, apply the anti-Reynolds
operator $\tfrac{1}{|W|}\sum \epsilon(w) w(\cdots)$. The left-most
ideal is manifestly anti-invariant. On the right-side ideal we can
apply eq.~\eqref{eq:epsilonDelta} again, producing again a factor of
$\delta\simeq\det\big(\tfrac{\partial I_j}{\partial z_i}\big)$. Hence
the left and right side anti-invariants are the same,
\begin{equation}
  \left\langle
    \frac{\partial V}{\partial z_1}
    ,~\dots,~
    \frac{\partial V}{\partial z_n}
  \right\rangle^\epsilon
  =
  \det\big(\tfrac{\partial I_j}{\partial z_i}\big)
  \left\langle
    \frac{\partial V}{\partial I_1}
    ,~\dots,~
    \frac{\partial V}{\partial I_n}
  \right\rangle.
\end{equation}
To summarize,
\begin{equation}
  \begin{aligned}
    &&
    f &\in \Ann_{S^W}(\theta\Dbar_p)
    \\
    \Leftrightarrow& \quad&
    f \cdot \det\big(\tfrac{\partial I_j}{\partial z_i}\big)
    &\in
    \left\langle
    \tfrac{\partial V}{\partial z_1}
    ,~\dots,~
    \tfrac{\partial V}{\partial z_n}
    \right\rangle^\epsilon
    \\
    \Leftrightarrow& \quad&
    f \cdot \det\big(\tfrac{\partial I_j}{\partial z_i}\big)
    &\in
    \det\big(\tfrac{\partial I_j}{\partial z_i}\big)
    \left\langle
    \tfrac{\partial V}{\partial I_1}
    ,~\dots,~
    \tfrac{\partial V}{\partial I_n}
    \right\rangle
    \\
    \Leftrightarrow& \quad&
    f
    &\in 
    \left\langle
    \tfrac{\partial V}{\partial I_1}
    ,~\dots,~
    \tfrac{\partial V}{\partial I_n}
    \right\rangle
  \end{aligned}
\end{equation}
and the annihilator ideal is the gradient ideal of the Landau-Ginzburg
potential with respect to the invariants,
\begin{equation}
  \Ann_{S^W}(\theta\Dbar_p)
  =
  \left\langle
    \tfrac{\partial V}{\partial I_1}
    ,~\dots,~
    \tfrac{\partial V}{\partial I_n}
  \right\rangle
\end{equation}


\section{Non-Identity Blocks}

\subsection{More of the same}

Except for annoying book-keeping the remaining blocks corresponding to
the other orbits $[z]\in Z/W$, see table~\ref{table:Z}, can
be treated very much in the same way. Instead of points in the kernel
of $\psi^p_T$, see eq.~\eqref{eq:psi_pT}, now consider the pre-images
of the orbit $[z]$. The corresponding part of the group ring
$\F_p[P/p\Qlg]$ is now a free module over $\F_p[P/pP]$, one copy for each
$z\in Z$ in the orbit $[z]$ and permuted by the Weyl group
action. The identification of the $z$-block of the fusion ring with
the annihilator ideal of the Weyl denominator carries over, the only
difference is that the symmetry is now the stabilizer
$W_z=\mathrm{Stab}_W(z) \subset W$. However, as if there were not
enough special cases yet, Frobenius can and sometimes does permute the
$Z/W$ orbits. If Frobenius does not move the orbit then, again by Chevalley, the invariant polynomials $I^z_k$ are
\begin{equation}
  \F_p[z_1,~ \dots,~ z_n]^{W_z} = \F_p[I^z_1,~ \dots,~ I^z_n]
\end{equation}
with the same $n=\rk(G)$, only that now the $W_z$-invariant basis
generators $I^z_k$ are possibly polynomials of lower degree.

If Frobenius does move the $Z/W$ orbit, then we need to
change to a larger field $\F_{q_z}$ with $q_z=p^{d_z}$, where $d_z$ is
the size of the Frobenius orbit of $[z]$. There, the $W_z$ action is
again linear and Chevalley applies. To avoid over-counting this gives
a single block for the orbit $Z/W/\mathrm{Frob}_p$. To summarize, the
Landau-Ginzburg potential $V$ is the same for each block, only the
invariant coordinates change on blocks with $W_z\not= W$:
\begin{equation}
  \label{eq:mod-p-result}
  R(G)/J_k\otimes\F_p
  =
  \prod_{[z]\in Z/W/\mathrm{Frob}_p} B_z
  =
  \prod_{[z]\in Z/W/\mathrm{Frob}_p}
  \F_{q_z}[I^z_1,~\dots,~I^z_n] \big/
  \left\langle
    \tfrac{\partial V}{\partial I^z_1}
    ,~\dots,~
    \tfrac{\partial V}{\partial I^z_n}
  \right\rangle
\end{equation}

\subsection{Local complete intersection}

For $E_8$ there is only the identity block, and
eq.~\eqref{eq:mod-p-result} makes the mod-$p$ fusion ring explicit as
a complete intersection. Though if there are multiple blocks then we
naively have $n \cdot |Z/W|$ ideal generators instead of $n$. The
block decomposition is also the decomposition
\begin{equation}
  R(G)/J_k\otimes\F_p
  =
  \prod_{\mfrak \supseteq J_k\otimes \F_p}
  \Big(
  R(G)/J_k\otimes\F_p
  \Big)_\mfrak
\end{equation}
by the localizations at the maximal ideals $\mfrak$ containing the
fusion ideal. Hence it is still a local complete intersection
(l.c.i.), meaning that its localization at each maximal ideal is a
complete intersection in the corresponding local ring.


\section{The Fusion Ring}

\subsection{Recap}

We are now ready to tie everything together.  Recall that we are
considering the specific case where the WZW level is $k+\hv=p$
prime. Since $p>\hv$, it is automatically odd and divides neither
$|W|$ nor $|Z|$. By eqn.~\eqref{eq:mod-p-result}, the mod-$p$ fusion
ring at $k+\hv=p$ prime decomposes into sectors
\begin{equation}
  \label{eq:result}
  R(G)/J_k\otimes\F_p
  =
  \prod_{[z]\in Z/W/\mathrm{Frob}_p}
  \F_{q_z}[I^z_1,~\dots,~I^z_n] \big/
  \left\langle
    \tfrac{\partial V}{\partial I^z_1}
    ,~\dots,~
    \tfrac{\partial V}{\partial I^z_n}
  \right\rangle
\end{equation}
each of which is a local complete intersection, with generators being
the gradient of the $W$-orbifold Landau-Ginzburg potential.

\subsection{The other primes}

So far, we only showed that the fusion ring is a local complete
intersection modulo $p=k+\hv$. Clearly, this could be a special
property of modulo-$p$ and we also need to check all other primes
$q\not=p$. Fortunately, this is much easier: the blocks are either
fields or, for some of the prime divisors of $|Z|$, group rings of
Abelian $q$-groups in characteristic $q$. Both are complete
intersections, see appendix~\ref{sec:otherprimes}.

\subsection{Local to global}

Clearly, a complete intersection over $\Z$ has to be a local complete
intersection modulo every prime, which is what we showed in
eq.~\eqref{eq:result} and appendix~\ref{sec:otherprimes}. We now
argue the converse.

First, we appeal to the fiberwise criterion for flat local finitely
presented complete intersection morphisms~\cite{EGA4_4}. A local
complete intersection over all primes $p$ is a local complete
intersection, that is, can be cut out by a regular sequence over a
smooth $\Z$-scheme. That does not yet imply that it is a complete
intersection by the same $n$ generators everywhere in a polynomial
ring, though.

The fusion ring is free of finite rank as a $\Z$-module, with basis
the integrable highest weight representations. In this basis the
coefficient of the trivial representation is a unimodular pairing,
$N_{ab}^0=\delta_{a,b^\ast}$, so the relative dualizing module
$\Hom_\Z\big(R(G)/J_k,~\Z\big) \simeq R(G)/J_k$ is trivial. For a
local complete intersection in a polynomial ring the dualizing module
is the dual of the determinant of the conormal
module~\cite{Eisenbud1995}, hence
\begin{equation}
  \Lambda^n \big(J_k/J_k^2\big) \simeq R(G)/J_k.
\end{equation}
As $R(G)/J_k$ has Krull dimension $1$, Serre's splitting
theorem~\cite{Serre1958} then shows that the conormal module
$J_k/J_k^2$ is not just projective of rank $n$ but free, that is,
generated by $n$ elements.

Finally, we use Mandal’s theorem~\cite{Mandal1984, Varma1990} for
ideals in a polynomial ring:\footnote{Specifically, the polynomial
  ring $A[x_n]$ over the Noetherian ring $A=\Z[x_1,~\dots,~x_{n-1}]$.}
If the ideal contains a polynomial that is monic in $X$, which is
automatic for $R(G)/J_k$ finite over $\Z$, and $J_k/J_k^2$ is
generated by $n \geq \dim\big(R(G)/J_k\big) + 2 = 3$ elements, then so
is $J_k$.  In this range, called \emph{stable} in loc.~cit., the
fusion ring is therefore a global complete intersection. So this
nicely complements the known cases of when the fusion ring is a global
complete intersection, see section~\ref{sec:CI}:
\begin{itemize}
\item $\rk(G)=1$ is well-known, $R(SU(2))/J_k$ is a complete intersection.
\item $\rk(G)=2$ is a complete intersection due to
  Andersen~\cite{Andersen}.
\item $\rk(G)\geq 3$ is a complete intersection by the argument
  in this section.
\end{itemize}

\subsection{Composite integers}

In the stable range $\rk(G)\geq 3$ the implication
\begin{equation}
  R(G)/J_k \otimes \F_p
  \quad\text{C.I. for all primes $p$}
  \quad
  \Rightarrow
  \quad
  R(G)/J_k
  \quad\text{a complete intersection over $\Z$}
\end{equation}
holds for all levels $k$. What was level-specific was the calculation
that $R(G)/J_k \otimes \F_p$ is a complete intersection. For a
composite level
\begin{equation}
  k + \hv = \prod_i p_i^{e_i}
\end{equation}
consisting of multiple prime factors, the same approach seems to work:
A Chinese Remainder Theorem decomposition of the fusion ring lets us
look at one prime factor $p_i^{e_i}$ at a time. Connect it to a
Landau-Ginzburg potential, and argue that it is a complete
intersection. The book-keeping is rather annoying, though, and we will
not attempt to write out the details here.


\appendix

\section{The Other Primes}
\label{sec:otherprimes}

In this appendix we show that the fusion ring at $k+\hv=p$ prime is a
local complete intersection modulo all other primes $q\not=p$. As
mentioned before, this is comparatively boring which is why it is
banished to this appendix.

We work over the algebraic closure $\overline{\F}_q$, which does not
affect the question. The identification of the fusion ring with the
multiples of the Weyl denominator in section~\ref{sec:weyl} did not
depend on the prime. Let $Z_q$ be the $q$-part of $Z=P/\Qlg$, then the
group ring decomposes into local rings
\begin{equation}
  R(G)/J_k \otimes \overline{\F}_q
  \simeq
  \big(R(G) \otimes \overline{\F}_q\big) \cdot \Dbar_q
  \subset
  \overline{\F}_q\big[P/p\Qlg\big]
  =
  \prod_{t} \overline{\F}_q[Z_q]
\end{equation}
where $t$ runs over the points of $T_k$ of order prime to $q$. For
each $W$-orbit of such $t$ there is one block $B_t$ of the fusion
ring, generated by the component $D_t\in \overline{\F}_q[Z_q]$ of the
Weyl denominator. The Verlinde points that reduce to it modulo $q$ are
the regular points $tc$, where $c\in T_k$ is of $q$-power order, and
$\dim B_t$ is the number of their $W$-orbits. If there is only one
then $B_t$ is a field and there is nothing to show, in particular if
$q$ does not divide $|Z|$.

The key observation is that the sum of the coefficients of $D_t$ is
the value $D(t)$ of the Weyl denominator modulo $q$. If $t$ is regular
then this is non-zero, so $D_t$ is a unit and $B_t$ is a subring of
$\overline{\F}_q[Z_q]$. Moreover, different $tc$ are never
$W$-conjugate, as a Weyl group element relating them would have to fix
$t$. So if all $tc$ are regular, then $\dim B_t = |Z_q|$ forces
\begin{equation}
  \label{eq:groupringblock}
  B_t = \overline{\F}_q[Z_q]
  \simeq
  \overline{\F}_q[y_1, \dots, y_r] \big/
  \big\langle y_1^{q^{e_1}}, \dots, y_r^{q^{e_r}} \big\rangle
  ,\qquad
  Z_q = \prod_{i=1}^r \Z/q^{e_i},
\end{equation}
which is a complete intersection.
\begin{itemize}
\item If $G$ is simply laced then the $c$ are central, so $tc$ is
  regular if and only if $t$ is. All blocks are of the form
  eq.~\eqref{eq:groupringblock}.
\item For $B_n$ and $F_4$ the only prime is $q=2$, and $|Z|=4$. Long
  roots take the same value on $tc$ and $t$, and short roots the same
  value up to sign. As $t$ is of odd order, a short root $\beta$ can
  only vanish on $tc$ if $e^\beta(c)=1$ and it already vanishes on
  $t$. Hence, if $t$ is regular then so are all four $tc$ and the
  block is eq.~\eqref{eq:groupringblock}. Otherwise at most the two
  $tc$ with $e^\beta(c)=-1$ are regular, and they are exchanged by
  the reflection in $\beta$. Then the block is a field.
\item The remaining $C_n$ and $G_2$ are already known to be complete
  intersections over $\Z$, see section~\ref{sec:CI}.
\end{itemize}
To summarize, for every prime $q\not=p$ the blocks of
$R(G)/J_k\otimes\overline{\F}_q$ are either fields or group rings of
the form eq.~\eqref{eq:groupringblock}, and the fusion ring is a local
complete intersection modulo every prime.



\printbibliography


\end{document}